\documentclass[a4paper,authorcolumns,UKenglish,thm-restate]{lipics-v2021}

\hideLIPIcs

\newcommand{\capref}[1]{\textsf{\textbf{\subref{#1}}}}
\usepackage{mathtools}
\usepackage{complexity}

\usepackage{tikz}
\usetikzlibrary{math}
\usepackage[ruled,noend,linesnumbered]{algorithm2e}
\SetNlSty{textrm}{}{}
\makeatletter
\AddToHook{cmd/algocf@addskiptotal/after}{%
    \ifalgocf@optAlgoNoLine\else
        \advance\skiptotal by 0.4pt\relax
    \fi
}
\makeatother

\newtheorem{question}[definition]{Question}

\definecolor{goodRed}{rgb}{0.82 0.13 0.32}
\definecolor{goodBlue}{rgb}{0.22 0.25 0.78}
\definecolor{goodCyan}{rgb}{0.24 0.76 0.74}

\newcommand{\problem}[1]{\textrm{\textup{\textsc{(#1)-Cover Problem}}}}
\newcommand{\bO}{\mathcal{O}}
\newcommand{\sigTrue}{\mathtt{true}}
\newcommand{\sigFalse}{\mathtt{false}}
\newcommand{\varTrue}{\sigTrue}
\newcommand{\varFalse}{\sigFalse}
\newcommand{\prSAT}{\textup{3\nobreakdash-SAT}}
\newcommand{\prPMSAT}{\textup{\textsc{Planar Monotone 3\nobreakdash-SAT}}}

\graphicspath{{./figures/}}

\usepackage{CJKutf8}
\title{Covering Unit Grid Graph Edges with Identical Rectangles is Hard}

\author{Emilie Cloutier}{Independent Researcher, Toronto, Canada}{emicloutier@gmail.com}{}{}
\author{Jonas Friemel}{Bochum University of Applied Sciences, Germany}{jonas.friemel@hs-bochum.de}{https://orcid.org/0009-0009-6270-4779}{}
\author{Haruya Imamura}{Kyushu Institute of Technology, Japan}{imamura.haruya389@mail.kyutech.jp}{https://orcid.org/0009-0007-0901-6542}{}
\author{Yasuaki Kobayashi}{Hokkaido University, Japan}{koba@ist.hokudai.ac.jp}{https://orcid.org/0000-0003-3244-6915}{}
\author{Ramin Kosfeld}{TU Braunschweig, Germany}{kosfeld@ibr.cs.tu-bs.de}{https://orcid.org/0000-0002-1081-2454}{}
\author{Moira MacNeil}{Lakehead University, Thunder Bay, Canada}{moira.macneil@lakeheadu.ca}{https://orcid.org/0000-0002-2197-8484}{}
\author{Toshiki Saitoh}{Kyushu Institute of Technology, Japan}{toshikis@ai.kyutech.ac.jp}{https://orcid.org/0000-0003-4676-5167}{}
\author{Takumi Shiota}{University of Hyogo, Japan}{takumi\_shiota@gsis.u-hyogo.ac.jp}{https://orcid.org/0009-0002-5181-324X}{}
\author{Kaiyu Wu}{Lakehead University, Thunder Bay, Canada}{kwu22@lakeheadu.ca}{https://orcid.org/0000-0001-7562-1336}{}

\authorrunning{Cloutier, Friemel, Imamura, Kobayashi, Kosfeld, MacNeil, Saitoh, Shiota, and Wu}

\Copyright{Emilie Cloutier, Jonas Friemel, Haruya Imamura, Yasuaki Kobayashi, Ramin Kosfeld, Moira MacNeil, Toshiki Saitoh, Takumi Shiota, and Kaiyu Wu}



\funding{This work was partially funded by JSPS \mbox{KAKENHI} Grant Number JP25K24391 and by the Deutsche Forschungsgemeinschaft (DFG, German Research Foundation) -- 530918134 (project SpaceAnts).}

\nolinenumbers

\begin{document}
    \maketitle

    \begin{abstract}
        Motivated by a question raised at the open problem session of CCCG 2025, we explore the problem of covering exactly the edges of a unit grid subgraph with the edges of identical fixed-size rectangles.
        We prove that covering such a graph using $1\times 1$ squares can be done in polynomial time, and otherwise the problem is \NP-complete.
        We further give an \FPT{} algorithm for unit grid subgraphs with bounded height, and show that well-known approximation results can be extended to this~problem.
    \end{abstract}

    \section{Introduction}

\begin{figure}
    \centering
    \includegraphics{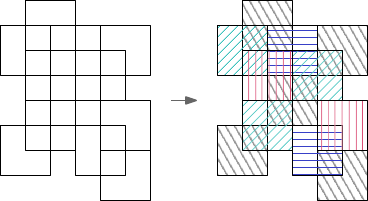}
    \caption{Example for the \problem{$2 \times 2$} and a valid solution for $k\geq12$, as posed at CCCG 2025~\cite{cccg2025-open-problems}.}
    \label{fig:example}
\end{figure}

Consider a finite subgraph of the infinite two-dimensional unit grid graph (a \emph{unit grid subgraph}), i.e., a graph with vertices that are a subset of integer lattice points in $\mathbb{Z}^2$ and whose edges are the unit horizontal and vertical grid segments.
The problem of covering the edge set of a subgraph of the unit grid graph by a small number of $2 \times 2$ squares, i.e., the cycle $C_8$ induced by the vertices on the boundary of a $2 \times 2$ square, was posed by Takumi Shiota at the open problem session of CCCG 2025~\cite{cccg2025-open-problems}. The question discussed at the conference was:
\begin{question}
\label{q1}
Given a unit grid subgraph~$G$ with vertex set $V \subseteq \mathbb{Z}^2$, edge set~$E$ and an integer~$k$, do there exist at most~$k$ (possibly overlapping) induced $2 \times 2$ squares such that the union of the edges of these squares is exactly~$E$?
\end{question}
An example instance is shown in Figure~\ref{fig:example}.

It is possible to decide in polynomial time whether~$G$ can be covered with an unlimited number of $2 \times 2$ squares, by checking if they can be placed starting in the top left corner of~$G$.
However, for an input integer~$k$, it is not immediately clear whether the corresponding decision problem is polynomial-time solvable.

We generalize the setting to consider covering~$G$ with (non-rotating) rectangles of height~$h$ and width~$w$ for positive integers $h, w$.

\begin{question}[The \problem{$h \times w$}]
    \label{q2}
    Given a unit grid subgraph~$G$ with vertex set $V \subseteq \mathbb{Z}^2$, edge set~$E$ and an integer~$k$, do at most~$k$ (possibly overlapping) $h \times w$ rectangles of height~$h$ and width~$w$ exist such that the union of the boundary edges of these rectangles is exactly~$E$?
\end{question}

In this work, we show that the \problem{${h \times w}$} is \NP\nobreakdash-complete for all $h, w$ by reduction from \prPMSAT{}, except for $h = w = 1$, which can be decided in polynomial time.
Further, we give an \FPT{} algorithm for unit grid subgraphs with bounded height.
Finally, we show that two well-known approximation results for covering and packing problems also apply to the~\mbox{\problem{$h \times w$}}.

Work on this paper was initiated at the open problem session of CCCG 2025, where Question~\ref{q1} was posed.
In July 2026, we presented all results of this work  at the Summer LA Symposium~\cite{la-symposium}, including the answer to Question~\ref{q2} (therefore also settling Question~\ref{q1}), as well as the complementary positive results.
On November 30, 2026, a preprint showing \NP-hardness of the \problem{$2 \times 2$} was uploaded to Hexagon by Mingxuan Wu and Yijun Pan, independently answering Question~\ref{q1}~\cite{hexagon:2611.01421v1}.
A second preprint extending the \NP-hardness to $w \times w$ squares and showing polynomial-time decidability for unit squares was uploaded to Hexagon by Mingxuan Wu on December 14, 2026~\cite{hexagon:2612.01980v1}.

\subsection{Related work}

Covering rectangular polygons with axis-aligned rectangles has a long history in computational geometry.
Minimizing the number of rectangles in the \emph{interior covering} variant (i.e., requiring possibly overlapping rectangles to cover the interior of the polygon) is \NP-hard even in hole-free polygons~\cite{CulbersonR94}, and \APX-hard in polygons with holes~\cite{BermanD97}.
The hole-free variant can be 2\nobreakdash-approximated~\cite{Franzblau89}, and there exists a logarithmic approximation for polygons with holes~\cite{KumarR03}.
If we restrict the rectangles to be squares, the problem is polynomial-time solvable in hole-free polygons~\cite{Bar-YehudaB96,actuallyPolySquareCover}, but remains \NP-hard in polygons with holes~\cite{aupperle1988covering}.
In the \emph{boundary cover} variant, only the boundary of the polygon needs to be covered by rectangles.
Like the interior variant it is \NP-hard without holes and \APX-hard if the polygon contains holes~\cite{BermanD97,CulbersonR94}.
Recently, a PTAS was presented for the hole-free boundary cover variant~\cite{Roy25}.
Another classical variant is the \emph{partition} (or dissection) of rectangular polygons into a minimum number of rectangles, which is solvable in polynomial time, even with holes~\cite{ImaiA86,LiouTL89,SoltanG93}.
Restricted to squares that touch the polygon boundary, rectangles with irrational aspect ratio cannot be partitioned into a finite number of squares, therefore Spillner~\cite{Spillner06} studied the square partition variant for polyominoes.
Above, unlike in our setting, the size of the covering rectangles can be chosen arbitrarily for every shape.

Closely related to covering is \emph{packing}, where objects may not overlap.
Packing $2 \times 2$ squares into a rectilinear polygon with integer coordinates is \NP-hard if the polygon has holes~\cite{fowler1981optimal}, but was conjectured to be polynomially-time solvable in polygons without holes~\cite{simple-packing-conjecture}.
However, it was recently shown that the problem remains \NP-hard in hole-free polygons~\cite{simple-packing-hard}.

These reductions also yield \NP-hardness for optimally covering rectilinear polygons by identical axis-aligned squares.
This problem is used as the first example by Hochbaum and Maass to present their famous PTAS technique for packing and covering problems~\cite{hochbaum1985approximation}.
Note that this problem differs from our setting as the entire area and not specific edges inside the polygon must be covered.

Iwama, Miyano, and Ono~\cite{excel} investigate a setting inspired by spreadsheet applications where specific edges on a grid must be drawn by applying formatting templates on chosen rectangles.
In contrast to our problem, this setting allows for rectangles of arbitrary size, multiple templates, and removing edges.

Finally, Kundu, Lokshtanov, Nandi, Saurabh, and Singanporia~\cite{KunduCoveringPoints2026} recently studied the problem of covering points in the plane by the boundaries of prescribed or freely placeable rectangles, parameterized by their number.

    \section{Covering grid edges with rectangles is \textsf{NP}-hard}
\label{sec:hardness}

In this section, we show, via a reduction from \prPMSAT{}, defined below, that covering a unit grid subgraph using rectangles of any fixed integer side lengths (other than $1 \times 1$) is \NP\nobreakdash-hard. We show how to encode a variable, how to propagate its value, and how to ensure that at least one literal is satisfied in every clause.
For ease of presentation, we first focus on covering the edges of a unit grid subgraph using $1 \times 2$ rectangles.

\begin{definition}
    An instance of \prPMSAT{} is a \prSAT{} instance with a graph representation that can be embedded on the plane such that variables lie on the $x$-axis, edges connecting variables to clauses form a planar graph, every clause contains only positive literals or only negative literals, and positive clauses lie above the $x$-axis whereas negative clauses lie below the $x$-axis.
\end{definition}

\begin{figure}[b]
  \centering%
  \begin{tikzpicture}[x=5.7mm, y=5.7mm, line width=0.7pt,
    var/.style={draw, fill=black!10, font=\small, inner ysep=0.5mm,
      minimum width=13mm, minimum height=4.5mm},
    cls/.style={draw, fill=white, font=\small, inner ysep=0.5mm,
      minimum height=4.5mm}]
  \useasboundingbox (1.5,-2.85) rectangle (16.5,2.85);
  \def\dx{3.0}
  \foreach \i in {1,...,5}{
    \node[var] (x\i) at (\dx*\i,0) {$X_{\i}$};
  }
  \node[cls, minimum width=30.8mm] at (5.75,1.3) {$X_1 \lor X_2 \lor X_3$};
  \node[cls, minimum width=30.8mm] at (12.25,1.3) {$X_3 \lor X_4 \lor X_5$};
  \node[cls, minimum width=81.2mm] at (9.0,2.6) {$X_1 \lor X_3 \lor X_5$};
  \draw (3.5,0.9) -- (3.5,0.4); 
  \draw (6.0,0.9) -- (6.0,0.4); 
  \draw (8.0,0.9) -- (8.0,0.4); 
  \draw (10.0,0.9) -- (10.0,0.4); 
  \draw (12.0,0.9) -- (12.0,0.4); 
  \draw (14.5,0.9) -- (14.5,0.4); 
  \draw (2.5,2.2) -- (2.5,0.4); 
  \draw (9.0,2.2) -- (9.0,0.4); 
  \draw (15.5,2.2) -- (15.5,0.4); 
  \node[cls, minimum width=36.6mm] at (8.75,-1.3) {$\neg X_2 \lor \neg X_3 \lor \neg X_4$};
  \draw (6.0,-0.9) -- (6.0,-0.4); 
  \draw (9.0,-0.9) -- (9.0,-0.4); 
  \draw (11.5,-0.9) -- (11.5,-0.4); 
  \node[cls, minimum width=78.4mm] at (9.0,-2.6) {$\neg X_1 \lor \neg X_4 \lor \neg X_5$};
  \draw (3.0,-2.2) -- (3.0,-0.4); 
  \draw (12.5,-2.2) -- (12.5,-0.4); 
  \draw (15.0,-2.2) -- (15.0,-0.4); 
\end{tikzpicture}%
%
  \caption{%
    An example instance of \prPMSAT{}.
    Setting $X_1$, $X_2$, and $X_5$ to $\varTrue$ and $X_3$ and $X_4$ to $\varFalse$ satisfies all clauses.
  }
  \label{fig:pm3sat}
\end{figure}
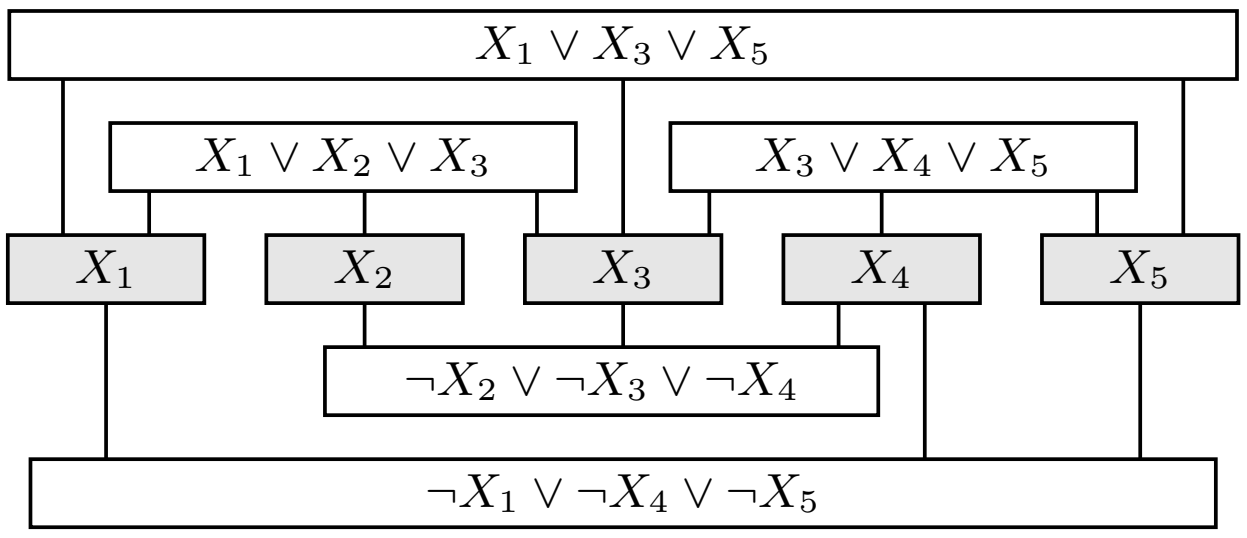

See Figure~\ref{fig:pm3sat}.
De Berg and Khosravi~\cite{deBerg2010} showed that this variant of \textsc{Planar} \prSAT{} is \NP-hard.
Its key feature is that for a given variable, the edges representing the positive literals and the edges representing the negative literals respectively form contiguous blocks in an embedding with integer coordinates.
Such an embedding can be found in polynomial time~\cite{deBerg2010}.
Without loss of generality, each clause consists of exactly three (possibly duplicated) literals.
We can also assume that any given formula contains at least one positive and one negative literal for each variable.

\begin{definition}
    Let $G$ be a unit grid subgraph. We say that a $1 \times 2$ rectangle $R$ is \emph{feasible} if it is a subgraph of $G$. We say that $R$ is \emph{mandatory} if for some edge~$e$ of~$G$, $R$ is the only feasible rectangle containing $e$.
\end{definition}

For ease of presentation, we refer to feasible rectangles simply as \emph{rectangles}. We refer to rectangles that we select as a part of our covering set as \emph{covering rectangles}. Mandatory rectangles are always covering rectangles.

A $1 \times 2$ rectangle consists of two vertical edges and four horizontal edges. Given a vertical edge in $G$, there are at most two feasible rectangles containing this vertical edge. Given a horizontal edge in $G$, there are at most four feasible rectangles containing this horizontal~edge.

Consider an instance consisting only of two horizontally adjacent rectangles~$R_1$ and~$R_2$. The vertical edge between~$R_1$ and~$R_2$ can be covered by either one. However, because we still need to cover all the other edges, we are forced to include both~$R_1$ and~$R_2$ into our covering set (i.e., $R_1$ and~$R_2$ are mandatory).

\begin{figure}
    \centering%
    \includegraphics{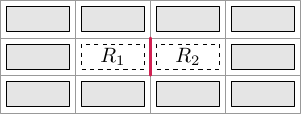}%
    \caption{%
        The light gray edges need to be covered by rectangles.
        The bold red vertical edge is shared between~$R_1$ and~$R_2$ (dashed black rectangles), so at least one of them must be in the covering set.
        By surrounding~$R_1$ and~$R_2$ with mandatory rectangles (black rectangles with gray fill), we do not need to include both.
    }
    \label{fig:app-choice}
\end{figure}

To ensure that one of the two choices suffices to cover the enclosed edge, we can surround the two rectangles with other rectangles which are mandatory and cover the remaining edges of~$R_1$ and~$R_2$, see Figure~\ref{fig:app-choice}.
In this reduction, we use the choice between~$R_1$ and~$R_2$ to represent and propagate variable assignments.

Expanding on this idea, suppose that we have a sequence of horizontally adjacent rectangles. To ensure that none of them is mandatory, we cover all horizontal edges with mandatory rectangles.

\begin{definition}
    A horizontal (resp.~vertical) insulated wire consists of three rows (columns) of $1 \times 2$ rectangles. The two outside rows (columns) consist of mandatory rectangles, which we call the \emph{insulating} layers. The inner row (column) is the \emph{signal} layer, the vertical (horizontal) edges in the signal layer are \emph{signal edges}, and the horizontal (vertical) edges in the signal layer are \emph{boundary edges}.
\end{definition}

\begin{figure}[tb]
    \centering
    \includegraphics{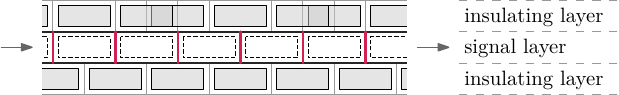}
    \caption{%
        Anatomy of a horizontal insulated wire, consisting of the two insulating layers and the signal layer.
        In the signal layer, the signal edges (bold red) are the vertical intersections of the rectangles that make up the signal layer.
        The boundary edges (bold black) are the horizontal edges shared between the signal layer and the insulating layers.
        These are the edges that must be covered by mandatory rectangles (black-gray rectangles) from the insulating layers to ensure that none of the rectangles in the signal layer are mandatory.
        As long as the insulating layers maintain this property and only consist of mandatory rectangles, they can be aligned with the signal layer or offset.
        The alignment can also be flipped with overlapping mandatory rectangles, see the top insulating layer.
    }
    \label{fig:app-wire}
\end{figure}

See Figure~\ref{fig:app-wire}.
All gadgets are constructed in a way that enforces the coverage of the insulating layer (including the boundary edges of the signal layer) by mandatory rectangles.
Once all mandatory rectangles are included in the covering set, the only edges not yet covered are the signal edges of the signal layer.
These can now be covered optimally by choosing every other rectangle in the signal layer.
This covers all signal edges using one covering rectangle each.
As above, there are two ways to perform this alternating covering, which allows us to encode the variable assignment.

Note that we allow variations to the structure of the insulating layers.
Since the purpose of the insulating layers is solely to cover all boundary edges, their rectangles may be aligned to the signal layer or be offset, and this alignment may change.
In Figure~\ref{fig:app-wire}, the bottom insulating layer is offset to the signal layer along the entire wire, but the top insulating layer is not.

To capture which set of alternating rectangles are chosen, we consider pairs of two adjacent $1 \times 2$ rectangles. We divide the signal layer conceptually into a sequence of these pairs, which we denote as \emph{signal blocks}. We give an orientation to the signal layer of a wire, which is the direction of propagation of the signal, defining the \emph{front} and \emph{back} rectangle in each signal block. For example, if the signal is traveling to the right, as in Figure~\ref{fig:app-wire}, the left rectangle of the signal block is the back rectangle and the right rectangle is the front rectangle.

Since the signal layer can be covered using only a single rectangle per signal block, we assume (for now) that we only require one rectangle in each signal block -- either the front or the back.

\begin{figure}
    \centering
    \includegraphics{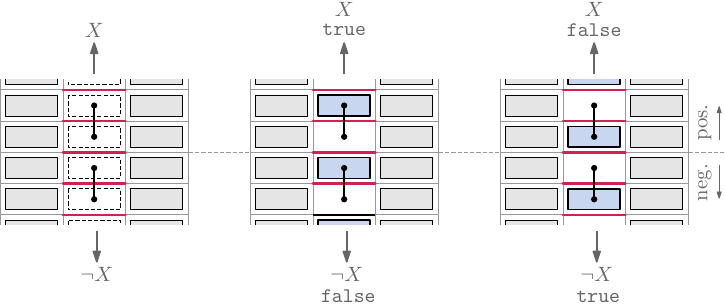}
    \caption{%
        The variable gadget.
        The black rectangles with gray fill are mandatory and form the insulating layers,
        the dashed rectangles form the signal layer.
        Signal layer rectangles are partitioned into pairs that form the signal blocks, indicated by connected nodes.
        The bold red edges are the signal edges.
        In positive signal blocks (above the $x$-axis, top half), the carried signal is $\sigTrue$ if the front rectangle is used (middle) and $\sigFalse$ otherwise (right).
        In negative signal blocks (below the $x$-axis, bottom half), the carried signal is reversed.
    }
    \label{fig:variable}
\end{figure}

\begin{definition}
    If the front rectangle is covered in a signal block, it carries a $\sigTrue$ signal.
    Conversely, if the back rectangle is covered, it carries a $\sigFalse$ signal.
\end{definition}

\begin{lemma}
    \label{lem:propagate}
    Consider two adjacent signal blocks.
    The signal carried in direction of propagation is one of $(\sigTrue, \sigTrue)$, $(\sigTrue, \sigFalse)$, or $(\sigFalse, \sigFalse)$.
\end{lemma}

\begin{proof}
    The signal cannot be $(\sigFalse, \sigTrue)$ because the signal edge shared by both signal blocks, see Figure~\ref{fig:variable}, is not covered.
\end{proof}

Since the direction of propagation is from a variable gadget to an OR-gate gadget (both gadgets are introduced hereafter), Lemma~\ref{lem:propagate} ensures that if a $\sigTrue$ signal arrives at an OR-gate gadget, then it already started as a $\sigTrue$ signal at the variable gadget.

Now we are ready to define our variable gadget which is just a part of a wire.
The idea is that if we define a single location in an insulated wire, we may view the wire as two signals which propagate in opposite directions.
We place all variable gadgets from left to right along the $x$-axis.

\begin{definition}
    A variable gadget consists of a vertical insulated wire with a fixed signal edge on the $x$-axis between two signal blocks, see Figure~\ref{fig:variable}.
    A variable gadget is the origin of two signals; one propagates up and represents $X$, the other propagates down and represents $\neg X$.
\end{definition}

With Lemma~\ref{lem:propagate}, a variable gadget carries different signals into both directions, or $\varFalse$ in both directions.
Therefore, Lemma~\ref{lem:propagate} immediately yields:

\begin{lemma}
    \label{lem:propagate-var}
    In a variable gadget, the assignment of truth values to $X$ and $\neg X$ is one of $(\varTrue, \varFalse)$, $(\varFalse, \varTrue)$ or $(\varFalse, \varFalse)$.
\end{lemma}

Given a variable gadget, using the insulated wire, we can propagate both~$X$ and~$\neg X$ vertically.
By Lemmas~\ref{lem:propagate} and~\ref{lem:propagate-var}, the pair $(X, \neg X)$ can never become $(\varTrue, \varTrue)$ when being propagated by the wires.

To connect to an OR-gate gadget, we need to construct wires that can reach any given coordinate sufficiently far away.
We also need to split wires to reach multiple clauses that use the same literal.

\subsection{Propagation-related gadgets}

We now introduce three gadgets that allow us to connect a variable gadget to any gadget, located at any (sufficiently far) coordinate, in any desired direction.

As the wire introduced before, the gadgets consist of a signal layer that propagates an assignment and insulating layers with mandatory rectangles that cover all ``exterior'' edges of the signal layer.

\begin{figure}[tb]
    $\vcenter{\hbox{\includegraphics{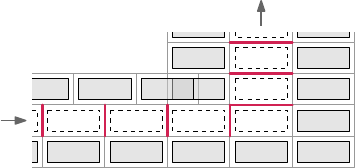}}}$%
    \hfill%
    $\vcenter{\hbox{\includegraphics{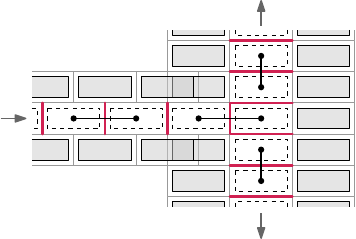}}}$%
    \caption{%
        Left:~The turn gadget.
        The edges of the insulating layer need an offset in the corner, resulting in two overlapping mandatory rectangles, to ensure that the fully enclosed corner rectangle is mandatory.
        Right:~The split gadget, made up of two horizontally mirrored turn gadgets, takes one signal and splits it into two.
        Signal blocks are not split.
    }
    \label{fig:turn-split}
\end{figure}

First is the \emph{turn gadget} in Figure~\ref{fig:turn-split} (left), which turns a horizontal insulated wire into a vertical insulated wire, or vice versa.
In the figure, all edges except the highlighted signal edges must be covered by mandatory rectangles.
Note that in this gadget,
the upper insulating layer of the horizontal part of the wire must be offset. Otherwise, the rectangle in the insulating layer on the inside of the turn is no longer mandatory.

Next, the \emph{split gadget}, depicted in Figure~\ref{fig:turn-split} (right), turns one horizontal insulated wire into two vertical insulated wires that carry the same signal.
It consists of two turn gadgets placed side by side.
The gadget placement may need to be shifted to ensure that the horizontal section of the gadget ends with a full signal block.

\begin{figure}
    \centering%
    \includegraphics{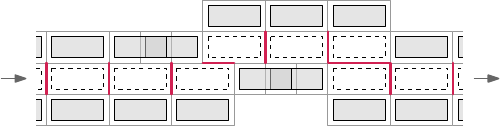}%
    \caption{%
        The shift gadget causes a single-unit shift to the horizontal wire alignment which allows us to reach any horizontal position.
    }
    \label{fig:app-shift}
\end{figure}

Finally, the \emph{shift gadget} takes a horizontal insulated wire and shifts it one unit horizontally, so that we may reach an $x$-coordinate of opposite parity compared to where we started.
This gadget is shown in Figure~\ref{fig:app-shift}.

\subsection{OR-gate gadget}

\begin{figure}[t]
    \begin{subfigure}{181pt}%
        \centering%
        \includegraphics[page=1]{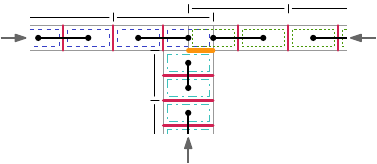}%
        \caption{}%
        \label{fig:or-gate-signals}%
    \end{subfigure}%
    \hfill%
    \begin{subfigure}{181pt}%
        \centering%
        \includegraphics[page=2]{1x2-or}%
        \caption{}%
        \label{fig:or-gate-mandatory}%
    \end{subfigure}%
    \vspace{0.2cm}%

    \begin{subfigure}{181pt}%
        \centering%
        \includegraphics[page=3]{1x2-or}%
        \caption{}%
        \label{fig:or-gate-ttf}%
    \end{subfigure}%
    \hfill%
    \begin{subfigure}{181pt}%
        \centering%
        \includegraphics[page=4]{1x2-or}%
        \caption{}%
        \label{fig:or-gate-fff}%
    \end{subfigure}%
    \caption{%
        The OR-gate gadget.
        \capref{fig:or-gate-signals}~The signal layers of the three wires with highlighted signal blocks.
        The front rectangles of the signal blocks of three wires all intersect the bold orange edge.
        \capref{fig:or-gate-mandatory}~The full gadget with the mandatory rectangles (gray fill) of the insulating layers.
        Two mandatory rectangles are added in the horizontal signal layer with two additional vertical edges to ensure that the edges adjacent to the highlighted edge do not force the placement of front rectangles in any of the signal blocks.
        \capref{fig:or-gate-ttf}~The left and bottom wire carry a $\sigTrue$ signal, the right wire carries a $\sigFalse$ signal.
        Therefore, the bold orange edge is covered by two rectangles.
        \capref{fig:or-gate-fff}~All wires carry a $\sigFalse$ signal.
        The bold orange edge is not covered by any rectangle, so an additional rectangle is required.
    }%
    \label{fig:or-gate}%
\end{figure}

Now that we can construct wires between gadgets in any position, it remains to model the clauses with an OR-gate gadget. This gadget can be covered by the minimum number of rectangles if and only if at least one of its three incoming wires carries a $\sigTrue$ signal.
This is enabled by overlapping three wires such that the intersection of these wires contains a horizontal edge which can be covered by any of the three incoming front rectangles.
If however all wires carry a $\sigFalse$ signal, this edge requires an additional rectangle.
We depict the OR-gate gadget in Figure~\ref{fig:or-gate}, where the edge shared by all wires is highlighted in orange.
The remaining edges of the gadget result from the usual insulation of the three wires.

Figure~\ref{fig:or-gate}\subref{fig:or-gate-signals} shows the signal layers of the three incoming wires, shown in different colors and dash patterns.
The signal edges are highlighted in red bolded lines.
Figure~\ref{fig:or-gate}\subref{fig:or-gate-mandatory} shows the full gadget with the mandatory rectangles making up the insulating layers, as well as two further mandatory rectangles placed inside the signal layer itself.
The key observation is that all of these rectangles are indeed mandatory (each has an edge which only it can cover), they cover all boundary edges of the wires (the light gray non-highlighted edges in the top diagram), and none of the signal edges are covered by them.
Figures~\ref{fig:or-gate}\subref{fig:or-gate-ttf} and~\ref{fig:or-gate}\subref{fig:or-gate-fff} depict the rectangles for signals $(\sigTrue, \sigTrue, \sigFalse)$ and $(\sigFalse, \sigFalse, \sigFalse)$.

Combining the gadgets above, we get:
\begin{theorem}
    \label{thm:NP-hard-1x2}
    The \problem{$1 \times 2$} is \NP\nobreakdash-hard.
\end{theorem}
\begin{proof}
    We reduce from \prPMSAT{}, which is \NP-complete~\cite{deBerg2010}.
    We first turn the given formula into its embedded representation in polynomial time, and scale the coordinates properly to fit our gadgets.
    Note that the resulting integer coordinates remain polynomial in the size of the original formula.
    Now, for each variable in the embedding, we place a variable gadget, and for each clause, we place an OR-gate gadget.
    By Lemma~\ref{lem:propagate} and the propagation gadgets above, we can connect each wire representing a copy of a literal to its appropriate clause.
    By definition of \textsc{Planar} \prSAT{}, we can do so without wire crossings.

    As the number of gadgets needed is polynomial (e.g., a positive literal that is used in $m$ clauses needs $m-1$ split gadgets), the coordinate space of our unit grid subgraph is also polynomial and the construction is polynomial-time.

    By construction of the gadgets that make up the graph, every feasible rectangle is either mandatory or part of a signal block. Let $b$ be the number of signal blocks, and let $r$ be the number of mandatory rectangles.

    We claim that the \prPMSAT{} instance is satisfiable if and only if the minimum number of rectangles needed is $k \coloneq r + b$. Note that since every signal block requires at least one of the possible rectangle positions to be in the covering set, at least $r + b$ rectangles are always necessary.

    Suppose that the \prSAT{} instance is satisfiable. Then for each variable $X$ which is set to $\varTrue$, we propagate the $\sigTrue$ signal along the wires representing $X$ and the $\sigFalse$ signal along the wire representing $\neg X$ originating from the variable gadget of $X$. Signals from variables set to $\varFalse$ are propagated analogously.
    Since the variable assignments are satisfying, at least one of the wires to each OR-gate gadget carries a $\sigTrue$ signal, and thus every edge of these gadgets is covered. Therefore, $r + b$ rectangles suffice to cover the unit grid subgraph.

    Conversely, suppose that the instance can be covered using $r + b$ rectangles. Then we know that exactly one rectangle per signal block is used.
    Since all edges are covered, every OR-gate must have at least one $\sigTrue$ signal among its three wires.
    Now, by Lemma~\ref{lem:propagate}, every $\sigTrue$ signal arriving at the OR-gate gadget is also a $\sigTrue$ signal at the variable gadget.
    The variable gadget in turn enforces that either only positive or negative literals of a variable can carry a $\sigTrue$ signal.

    Thus, to identify a valid variable assignment for the \prSAT{} formula, we can examine each variable gadget. If the wires for $(X, \neg X)$ carry a $(\sigTrue, \sigFalse)$ signal, we set $X$ to $\varTrue$.
    Conversely, if the signal is $(\sigFalse, \sigTrue)$, we set $X$ to $\varFalse$.
    Note that $(\sigFalse, \sigFalse)$ may occur as well, but as it does not satisfy any clause, the variable can be assigned arbitrarily.
\end{proof}

Membership in \NP{} is trivial:
Given a set of $h \times w$ rectangles (up to~$k$), we can check in polynomial time if each rectangle is feasible and all edges are covered.

Additionally, scaling and rotating the \NP-hardness construction for $1 \times 2$ rectangles immediately implies that covering using \emph{any} other rectangles with integer side lengths, except $1 \times 1$, is \NP-hard, yielding the following main result.

\begin{figure}
    \centering
    \includegraphics{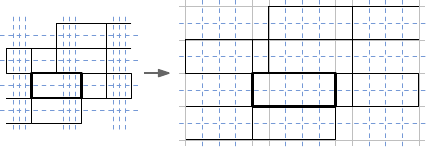}
    \caption{%
        Any instance of the \problem{$1 \times 2$} can be upscaled into an instance of the \problem{$h \times w$} for $h \geq 1$ and $w \geq 2$ where the same number of rectangles is required to cover it.
        The $(1 \times 2)$-instance on the left is upscaled to a $(2 \times 5)$-instance on the right.
        The edges of a single $1 \times 2$ rectangle of the \problem{$1 \times 2$} instance are highlighted in bold.
    }
    \label{fig:hardness-scale}
\end{figure}

\begin{corollary}
    The \problem{$h \times w$} is \NP-complete for all positive integers $h, w$ with $h + w > 2$.
\end{corollary}
\begin{proof}
    For the case of $2 \times 1$ rectangles, the proof is symmetrical (rotate the construction by 90 degrees).
    For $h \times w$ rectangles with $w \ne 1$, take the ${1 \times 2}$ construction and subdivide all vertical edges $h-1$ times to replace each vertical edge with $h$ vertical edges.
    Additionally, subdivide all horizontal edges with even $x$-coordinates $w-2$ times.
    See Figure~\ref{fig:hardness-scale} for an example.
    For $w = 1$, take the $2 \times 1$ construction and proceed analogously.
\end{proof}

    \section{Polynomial-time algorithms}

In this section, we give a polynomial-time algorithm for the \problem{$1 \times 1$}, an \FPT{} algorithm for grid subgraphs with bounded height, and two approximation algorithms.

\subsection{Covering with unit squares}

A unit square (or $1 \times 1$ square) is the cycle $C_4$ induced by the vertices on the boundary of a unit square.
Analogous to Section~\ref{sec:hardness}, we say that a unit square is \emph{feasible} if all four of its edges are present in the input graph~$G$, that is, it is a subgraph of~$G$.
Each cell of the grid corresponds to exactly one unit square.
We write $\mathcal{F}$ for the set of feasible cells, where squares are viewed as edge sets (subgraphs of~$G$) and cells as the corresponding faces (vertices of the grid dual).
This allows us to reduce the \problem{$1 \times 1$} to the minimum vertex cover problem on the dual-like graph.

Intuitively, as each edge lies on the boundary of at most two cells, the problem has a local structure that can be exploited.
We first cover the edges that belong to at most one feasible cell, where the instance is either infeasible or a square placement is forced, and then we reduce the remaining problem to the minimum vertex cover problem on a bipartite graph, which is solvable in polynomial time.

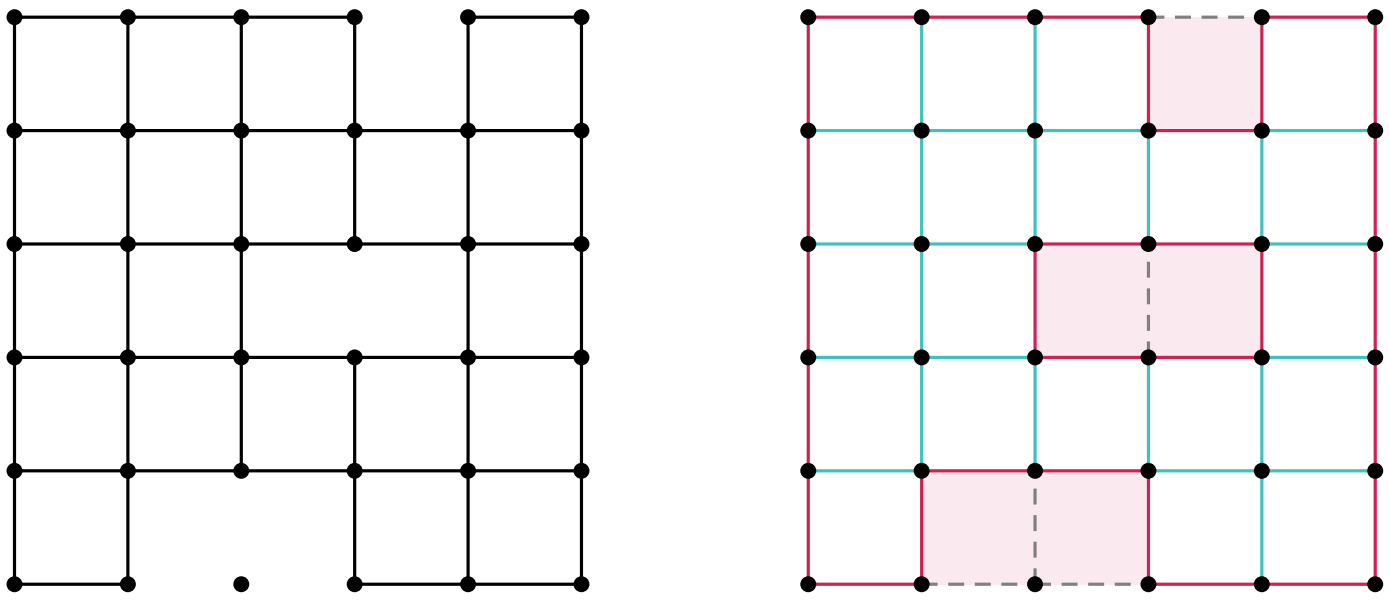
\begin{figure}[t]
\centering
\begin{tikzpicture}[scale=0.75]

  \tikzmath{\lwidth = 0.6pt;}

  \foreach \c in {0,3,4}{ \draw[black, line width=\lwidth] (\c,1) -- (\c+1,1); }
  \foreach \c in {0,1,4}{ \draw[black, line width=\lwidth] (\c,2) -- (\c+1,2); }
  \foreach \c in {0,1,4}{ \draw[black, line width=\lwidth] (\c,3) -- (\c+1,3); }
  \foreach \c in {0,1,2,4}{ \draw[black, line width=\lwidth] (\c,4) -- (\c+1,4); }
  \foreach \r in {1,2,3,4}{ \draw[black, line width=\lwidth] (1,\r) -- (1,\r+1); }
  \foreach \r in {1,3,4}{ \draw[black, line width=\lwidth] (2,\r) -- (2,\r+1); }
  \foreach \r in {1,3}{ \draw[black, line width=\lwidth] (3,\r) -- (3,\r+1); }
  \foreach \r in {0,1,3}{ \draw[black, line width=\lwidth] (4,\r) -- (4,\r+1); }
  \foreach \c in {0,3,4}{ \draw[black, line width=\lwidth] (\c,0) -- (\c+1,0); }
  \foreach \c in {0,1,2,4}{ \draw[black, line width=\lwidth] (\c,5) -- (\c+1,5); }
  \foreach \r in {0,...,4}{ \draw[black, line width=\lwidth] (0,\r) -- (0,\r+1); }
  \foreach \r in {0,...,4}{ \draw[black, line width=\lwidth] (5,\r) -- (5,\r+1); }
  \draw[black, line width=\lwidth] (1,0) -- (1,1);
  \draw[black, line width=\lwidth] (1,1) -- (2,1);
  \draw[black, line width=\lwidth] (2,1) -- (3,1);
  \draw[black, line width=\lwidth] (3,0) -- (3,1);
  \draw[black, line width=\lwidth] (2,2) -- (3,2);
  \draw[black, line width=\lwidth] (3,2) -- (4,2);
  \draw[black, line width=\lwidth] (2,3) -- (3,3);
  \draw[black, line width=\lwidth] (3,3) -- (4,3);
  \draw[black, line width=\lwidth] (2,2) -- (2,3);
  \draw[black, line width=\lwidth] (4,2) -- (4,3);
  \draw[black, line width=\lwidth] (3,4) -- (4,4);
  \draw[black, line width=\lwidth] (3,4) -- (3,5);
  \draw[black, line width=\lwidth] (4,4) -- (4,5);

  \foreach \r in {0,...,5}{
    \foreach \c in {0,...,5}{ \fill (\c,\r) circle (2pt); }
  }

  \begin{scope}[xshift=7cm]
  \fill[goodRed!10] (1,0) rectangle (2,1);
  \fill[goodRed!10] (2,0) rectangle (3,1);
  \fill[goodRed!10] (2,2) rectangle (3,3);
  \fill[goodRed!10] (3,2) rectangle (4,3);
  \fill[goodRed!10] (3,4) rectangle (4,5);

  \tikzmath{\lwidther = 0.6pt;}

  \foreach \c in {0,3,4}{ \draw[goodCyan, line width=\lwidther] (\c,1) -- (\c+1,1); }
  \foreach \c in {0,1,4}{ \draw[goodCyan, line width=\lwidther] (\c,2) -- (\c+1,2); }
  \foreach \c in {0,1,4}{ \draw[goodCyan, line width=\lwidther] (\c,3) -- (\c+1,3); }
  \foreach \c in {0,1,2,4}{ \draw[goodCyan, line width=\lwidther] (\c,4) -- (\c+1,4); }
  \foreach \r in {1,2,3,4}{ \draw[goodCyan, line width=\lwidther] (1,\r) -- (1,\r+1); }
  \foreach \r in {1,3,4}{ \draw[goodCyan, line width=\lwidther] (2,\r) -- (2,\r+1); }
  \foreach \r in {1,3}{ \draw[goodCyan, line width=\lwidther] (3,\r) -- (3,\r+1); }
  \foreach \r in {0,1,3}{ \draw[goodCyan, line width=\lwidther] (4,\r) -- (4,\r+1); }

  \foreach \c in {0,3,4}{ \draw[goodRed, line width=\lwidth] (\c,0) -- (\c+1,0); }
  \foreach \c in {0,1,2,4}{ \draw[goodRed, line width=\lwidth] (\c,5) -- (\c+1,5); }
  \foreach \r in {0,...,4}{ \draw[goodRed, line width=\lwidth] (0,\r) -- (0,\r+1); }
  \foreach \r in {0,...,4}{ \draw[goodRed, line width=\lwidth] (5,\r) -- (5,\r+1); }
  \draw[goodRed, line width=\lwidth] (1,0) -- (1,1);
  \draw[goodRed, line width=\lwidth] (1,1) -- (2,1);
  \draw[goodRed, line width=\lwidth] (2,1) -- (3,1);
  \draw[goodRed, line width=\lwidth] (3,0) -- (3,1);
  \draw[goodRed, line width=\lwidth] (2,2) -- (3,2);
  \draw[goodRed, line width=\lwidth] (3,2) -- (4,2);
  \draw[goodRed, line width=\lwidth] (2,3) -- (3,3);
  \draw[goodRed, line width=\lwidth] (3,3) -- (4,3);
  \draw[goodRed, line width=\lwidth] (2,2) -- (2,3);
  \draw[goodRed, line width=\lwidth] (4,2) -- (4,3);
  \draw[goodRed, line width=\lwidth] (3,4) -- (4,4);
  \draw[goodRed, line width=\lwidth] (3,4) -- (3,5);
  \draw[goodRed, line width=\lwidth] (4,4) -- (4,5);

  \draw[gray, dash pattern=on 3pt off 2pt, line width=\lwidth] (1,0) -- (2,0);
  \draw[gray, dash pattern=on 3pt off 2pt, line width=\lwidth] (2,0) -- (3,0);
  \draw[gray, dash pattern=on 3pt off 2pt, line width=\lwidth] (2,0) -- (2,1);
  \draw[gray, dash pattern=on 3pt off 2pt, line width=\lwidth] (3,2) -- (3,3);
  \draw[gray, dash pattern=on 3pt off 2pt, line width=\lwidth] (3,5) -- (4,5);

  \foreach \r in {0,...,5}{
    \foreach \c in {0,...,5}{ \fill (\c,\r) circle (2pt); }
  }
  \end{scope}

\end{tikzpicture}
\caption{Left: a unit grid subgraph~$G$ with five missing edges.
  Right: the edge classification.
  Cyan edges belong to two feasible cells,
  red edges belong to exactly one and force its selection,
  and dashed edges are absent from~$G$.
  Shaded cells are infeasible.}
\label{fig:edge-classification}
\end{figure}

\begin{theorem}
    The \problem{$1 \times 1$} is decidable in $\bO(|E|^{3/2})$ time.
\end{theorem}
\begin{proof}
Every edge $e \in E$ belongs to at most two cells in~$\mathcal{F}$, since each edge lies on the boundary of at most two adjacent cells (Figure~\ref{fig:edge-classification}).
If some edge belongs to no cell in~$\mathcal{F}$, then it cannot be covered, and the answer is immediately \textsf{No}.
If an edge belongs to exactly one cell in~$\mathcal{F}$, that cell must be included in any valid cover.
Let $M \subseteq \mathcal{F}$ be the set of cells forced in this way, where a cell forced by several edges is counted only once, and remove all edges covered by~$M$.
Every remaining edge then belongs to exactly two feasible cells.
This preprocessing takes time linear in the number of edges~$|E|$ of the input graph~$G$.

We now construct the \emph{restricted dual graph}~$G^*_{\mathcal{F}}$, whose vertices are the feasible cells with at least one remaining uncovered edge and which contains, for every remaining uncovered edge~$e$, the edge joining the two feasible cells $C_e$ and~$D_e$ that contain~$e$.
Covering the remaining edges of~$G$ is then equivalent to finding a minimum vertex cover of~$G^*_{\mathcal{F}}$, so the optimum equals $|M| + \tau(G^*_{\mathcal{F}})$, where $\tau$ denotes the vertex cover number.
Since $G^*_{\mathcal{F}}$ is a subgraph of the grid dual and hence bipartite, K\H{o}nig's theorem~\cite{Konig1916} gives us a minimum vertex cover via a maximum matching in $\bO(|E|^{3/2})$ time~\cite{HopcroftKarp1973}, as the number of vertices and edges in~$G^*_{\mathcal{F}}$ is linear in the number of edges~$|E|$ of the input graph~$G$.
\end{proof}

\subsection{Unit grid subgraphs with bounded height}

Consider an $m \times n$ unit grid subgraph~$G$, possibly with some edges missing, where~$m$ denotes the number of rows (row coordinates $0, \dots, {m - 1})$ and~$n$ the number of columns (column coordinates $0, \dots, {n - 1})$.
We give an \FPT{} algorithm parameterized by the height~$m$.
For ease of presentation, we first describe the algorithm for the \problem{$2 \times 2$}, and later extend it to covering with any $h \times w$ rectangles.

\begin{figure}[t]
\centering
\begin{tikzpicture}[scale=0.85]
  \foreach \r in {0,...,4}{
    \foreach \c in {0,...,4}{ \draw[gray!25] (\c,\r) -- (\c+1,\r); }
  }
  \foreach \r in {0,...,3}{
    \foreach \c in {0,...,5}{ \draw[gray!25] (\c,\r) -- (\c,\r+1); }
  }

  \tikzmath{\thick = 1.2pt;}

  \foreach \x in {1,2,3,4}{
    \draw[dashed, thin, gray!60] (\x,-0.3) -- (\x,4.3);
  }

  \draw[goodBlue, line width=\thick] (1,1) -- (1,2);
  \draw[goodBlue, line width=\thick] (1,2) -- (1,3);
  \draw[goodBlue, line width=\thick] (1,3) -- (2,3);
  \draw[goodBlue, line width=\thick] (1,1) -- (2,1);

  \draw[goodRed, densely dashed, line width=\thick] (2,3) -- (3,3);
  \draw[goodRed, densely dashed, line width=\thick] (2,1) -- (3,1);

  \draw[goodCyan, densely dotted, line width=\thick] (3,1) -- (3,2);
  \draw[goodCyan, densely dotted, line width=\thick] (3,2) -- (3,3);

  \foreach \r in {0,...,4}{
    \foreach \c in {0,...,5}{ \fill (\c,\r) circle (1.5pt); }
  }
  \foreach \p in {(1,1),(1,2),(1,3),(2,3),(3,3),(3,2),(3,1),(2,1)}{
    \fill[black] \p circle (2.2pt);
  }

  \node[goodBlue, font=\normalsize, anchor=south] at (1.5,4.4) {$E_c$};
  \node[goodRed, font=\normalsize, anchor=south] at (2.5,4.4) {$E_{c+1}$};
  \node[goodCyan!90!black, font=\normalsize, anchor=south] at (3.5,4.4) {$E_{c+2}$};

  \node[font=\normalsize] at (2,1.5) {$B(r,c)$};
\end{tikzpicture}
\caption{The eight perimeter edges of a $2\times 2$ square $B(r,c)$ belong to three consecutive column edge sets:
  four edges (blue, solid) in~$E_c$,
  two horizontal edges (red, dashed) in~$E_{c+1}$, and
  two vertical edges (cyan, dotted) in~$E_{c+2}$.}
\label{fig:block-columns}
\end{figure}
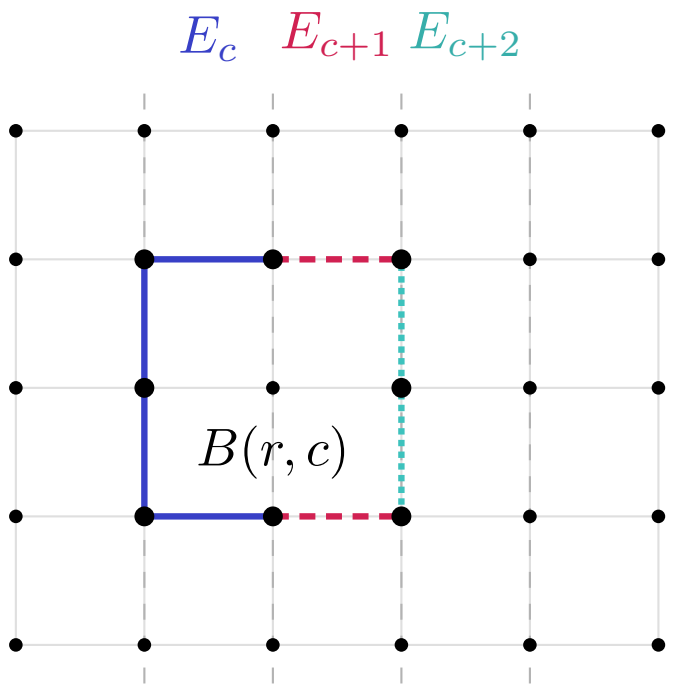

We write $B(r,c)$ for the $2 \times 2$ square at position~$(r,c)$, that is, the set of the eight unit grid edges on the boundary of the axis-aligned square with corners $(r,c)$ and~$(r+2,c+2)$; these edges form a cycle~$C_8$.
We say that $B(r,c)$ is \emph{feasible} if all eight of its perimeter edges are present in~$G$.
We write $E_c$ for the \emph{edge set of column~$c$}, consisting of the vertical edges $(r,c)$--$(r+1,c)$ ($m - 1$~edges) and the horizontal edges $(r,c)$--$(r,c+1)$ ($m$~edges), so that $|E_c| = 2m - 1$ for $0 \le c \le n-2$ and $|E_{n-1}| = m - 1$ (vertical edges only).
See Figure~\ref{fig:block-columns}.
The sets $E_0, E_1, \dots, E_{n-1}$ partition the edge set of the full grid.
Since~$G$ may have missing edges, we write $F_c \coloneqq E(G) \cap E_c$ for the edges of column~$c$ that actually need to be covered.

\begin{observation}\label{obs:locality}
The eight perimeter edges of $B(r,c)$ belong to $E_c \cup E_{c+1} \cup E_{c+2}$.
Consequently, the edges of $E_i$ can only be covered by rectangles whose left column is $i-2$, $i-1$, or~$i$.
\end{observation}

By Observation~\ref{obs:locality}, once we fix the placement of all rectangles with left column at most~$i$, we can check whether every edge in~$E_i$ is covered.
This motivates the left-to-right dynamic programming approach described in Algorithm~\ref{alg:fpt}.

Consider the set of row indices of feasible rectangles placed in column~$i$, i.e., we place $B(r,i)$ for each $r \in P_i$, where $0 \le r < m-2$.
We refer to these row indices as the \emph{feasible rows} in column~$i$.
Let $P_i$ be a subset of this set.
For each column~$j \in \{i,\,\allowbreak {i+1},\,\allowbreak {i+2}\}$, we write $\mathrm{cover}_j(P_i)$ for the set of edges in~$E_j$ covered by the rectangles at the feasible rows in~$P_i$.

We define the DP state $\mathrm{DP}[i][S_i][T_i]$ as the minimum number of rectangles needed to cover $E_0, \dots, E_{i-1}$ such that $S_i \subseteq E_i$ and $T_i \subseteq E_{i+1}$ are exactly the sets of edges covered in the next columns~$E_i$ and~$E_{i+1}$.
Since we only need to consider vertical edges for~$T_i$, it takes at most $2^{m-1}$ values rather than $2^{2m-1}$.
Note that $B(r,i)$ occupies the columns $i$, $i+1$, and~$i+2$, so no square can be placed in a column $i > n-3$ and $P_i = \varnothing$ is forced there.
The iterations for $i = n-2$ and $i = n-1$ therefore only verify that the remaining columns are covered; we put $E_j \coloneqq \varnothing$ for $j \ge n$ so that $\mathrm{cover}_j$ remains well-defined.

\begin{algorithm}[t]
\DontPrintSemicolon
\SetKwInOut{Init}{Init}
\Init{$\mathrm{DP}[0][\varnothing][\varnothing] \leftarrow 0$; all other entries $\leftarrow \infty$}
\For{$i = 0, 1, \dots, n - 1$}{
  \ForEach{$(S_i, T_i) \subseteq E_i \times E_{i+1}$ with $\mathrm{DP}[i][S_i][T_i] < \infty$}{
    \ForEach{$P_i \subseteq$ feasible rows in column $i$}{
      $U_i \leftarrow S_i \cup \mathrm{cover}_i(P_i)$\;
      \If{$U_i = F_i$}{
        $S_{i+1} \leftarrow T_i \cup \mathrm{cover}_{i+1}(P_i)$\;
        $T_{i+1} \leftarrow \mathrm{cover}_{i+2}(P_i)$\;
        $\mathrm{DP}[i+1][S_{i+1}][T_{i+1}] \leftarrow \min\bigl(\mathrm{DP}[i+1][S_{i+1}][T_{i+1}],\; \mathrm{DP}[i][S_i][T_i] + |P_i|\bigr)$\;
      }
    }
  }
}
\Return{$\mathrm{DP}[n][\varnothing][\varnothing]$}
\caption{\FPT{} algorithm for the \problem{$2 \times 2$} on an $m \times n$ grid.}
\label{alg:fpt}
\end{algorithm}

\begin{theorem}\label{thm:fpt}
The \problem{$2 \times 2$} on an $m \times n$ grid subgraph can be decided in $\bO(n \cdot m \cdot 16^{m})$~time.
\end{theorem}
\begin{proof}
The DP table has $n \cdot 2^{3m-2}$ entries: $n$ choices for the column index~$i$, $2^{2m-1}$ for~$S_i$, and $2^{m-1}$ for~$T_i$.
For each entry, we enumerate at most $2^{m-2}$ subsets~$P_i$ (one bit per row in $\{0,\dots,m-3\}$).
Each transition manipulates subsets of $\bO(m)$ edges, which takes $\bO(m)$ time when they are stored as bit vectors, giving a total running time of ${n \cdot 2^{3m-2} \cdot 2^{m-2} \cdot \bO(m)} = \bO(n \cdot m \cdot 2^{4m}) = \bO(n \cdot m \cdot 16^{m})$.
Hence the algorithm is fixed-parameter tractable in~$m$.
\end{proof}

The above approach extends naturally to arbitrary rectangle sizes.

\begin{corollary}\label{cor:fpt-general}
For any fixed positive integers $h$ and $w$, the \problem{$h \times w$} on an $m \times n$ grid subgraph can be decided in $\bO(n \cdot \mathrm{poly}(m,w) \cdot 2^{(2m-1)w-h})$~time.
\end{corollary}
\begin{proof}
    An $h \times w$ rectangle spans $w+1$ columns, so we require $w - 1$ carry-forward states $S_i^{(1)}, \dots, S_i^{(w-1)}$, each recording horizontal and vertical edges and thus taking at most $2^{2m-1}$ values, as well as a final state $T_i$ recording vertical edges with at most $2^{m - 1}$ values.
    The state space becomes $(2^{2m-1})^{w-1} \cdot 2^{m - 1} = 2^{(w-1)(2m-1)+m-1}$, and the number of feasible row indices per column is ${m - h}$, giving $2^{m-h}$ subsets.
    As in Algorithm~\ref{alg:fpt}, only the edges in $F_c$ have to be covered, and the last $w$ iterations merely verify the remaining columns.
    The total running time is
    \[
        n \cdot 2^{(w-1)(2m-1)+m-1} \cdot 2^{m-h} \cdot \mathrm{poly}(m,w) = \bO(n \cdot \mathrm{poly}(m,w) \cdot 2^{(2m-1)w-h}).\tag*{\qed}
    \]
    \renewcommand*{\qed}{}
\end{proof}

\subsection{Greedy approximation}

We can approximate the optimization variant of our problem using Johnson's well-known greedy approximation strategy for \textsc{Set Cover}~\cite{JohnsonSetCover1974}.
For constant~$h$ and~$w$, the approximation factor is also constant.

\begin{theorem}
  The optimization variant of the \problem{$h \times w$} can be approximated with factor $1 + \ln(2(h + w))$ in time $\bO(|E|)$ for fixed~$h$ and~$w$.
\end{theorem}
\begin{proof}
  For the optimization variant of \textsc{Set Cover}, Johnson~\cite{JohnsonSetCover1974} shows that a greedy algorithm that repeatedly selects a set covering the largest number of uncovered elements until all elements are covered is a $(1 + \ln k)$-approximation, where~$k$ is the size of the largest set in the problem instance.
  In our setting, the elements to be covered are the edges of the input graph~$G$, and each rectangle covers exactly $2h + 2w$ edges, yielding an approximation factor of $1 + \ln(2(h + w))$.

  For each integer $1, \dots, 2(h + w)$, we store a doubly linked list of feasible rectangles covering that number of uncovered edges.
  When a rectangle is selected, we scan its $2(h + w)$ boundary edges.
  For each newly covered edge, we use its incidence list to decrement the counts for all affected rectangles and move them to the appropriate list in constant time per incidence.
  There are at most~$|E|$ feasible rectangles and each update takes $2(h + w)$ time (after a linear-time initialization), yielding the stated runtime for fixed~$h$ and~$w$.
\end{proof}

    \section{Conclusion}

In this paper, we reduced from \prPMSAT{} to prove that the \problem{$h \times w$} is \NP-complete for $h + w > 2$. We further showed that the \problem{$1 \times 1$} can be decided in polynomial time and proposed an \FPT{} algorithm for solving the problem on grid graphs with bounded height.
Finally, we showed that greedily selecting the rectangle covering the most edges yields a constant-factor approximation for constant~$h$~and~$w$.

We are left with several natural directions for future work. Firstly, we would like to investigate if any of these results extend to settings where the covering shapes are of mixed sizes or not restricted to rectangles. Secondly, we are interested in approximation algorithms tailored to the problem.
For example, the well-known shifting strategy for covering problems by Hochbaum and Maass~\cite{hochbaum1985approximation} can be applied to yield a PTAS for our problem, although we do not give details here.
Given the highly geometric nature of the problem, it seems likely that a tailored approximation algorithm could yield better a approximation bound than the greedy algorithm without the impractical runtime requirements of the PTAS approach.
Finally, a natural extension is to consider grids of higher dimensions.

    \begin{CJK}{UTF8}{min}
        \bibliography{references}
    \end{CJK}
\end{document}